\documentclass[journal]{IEEEtran}
\newif\ifarxiv
\arxivtrue
\usepackage[utf8]{inputenc}
\usepackage[T1]{fontenc}
\usepackage{amsmath,amssymb,bm,mathtools}
\usepackage{booktabs}
\usepackage{multirow}
\usepackage{array}
\usepackage{graphicx}
\usepackage{xcolor}
\usepackage{tikz}
\usetikzlibrary{arrows.meta,calc}
\usepackage[ruled,linesnumbered]{algorithm2e}
\usepackage{url}
\usepackage[colorlinks=true,linkcolor=blue!60!black,citecolor=blue!60!black,urlcolor=blue!60!black]{hyperref}
\usepackage[capitalise,noabbrev]{cleveref}

\usepackage{cite}
\definecolor{niceblue}{rgb}{0.125, 0.406, 0.852}
\usepackage{seqsplit}

\usepackage{amsthm}
\newtheorem{theorem}{Theorem}

\newtheorem{definition}{Definition}
\newtheorem{assumption}{Assumption}

\crefname{assumption}{Assumption}{Assumptions}
\Crefname{assumption}{Assumption}{Assumptions}
\crefname{example}{Example}{Examples}
\crefname{remark}{Remark}{Remarks}

\newcommand{\R}{\mathbb{R}}
\newcommand{\N}{\mathcal{N}}
\newcommand{\Lb}{\mathcal{L}}
\newcommand{\G}{\mathcal{G}}
\newcommand{\E}{\mathcal{E}}
\newcommand{\X}{\mathcal{X}}
\newcommand{\Y}{\mathcal{Y}}
\newcommand{\Sm}{\mathcal{S}}

\newcommand{\Krsoc}{\mathcal{K}_{\mathrm{RSOC}}}
\newcommand{\Ksoc}{\mathcal{K}_{\mathrm{SOC}}}

\newcommand{\dt}{\tilde d}
\newcommand{\T}{\top}
\newcommand{\cert}{\Phi}
\newcommand{\lib}{L_K}
\newcommand{\lo}[1]{\underline{#1}}
\newcommand{\up}[1]{\overline{#1}}
\newcommand{\norm}[1]{\left\lVert #1 \right\rVert}

\DeclareMathOperator*{\argmax}{arg\,max}
\newcommand{\e}{\mathrm{e}}

\begin{document}

\title{ReCALL: Re-Certified Affine Lagrangian Lower Bounds on ACOPF Across Load Profiles}

\author{Saba~Rafiei and Samuel~Chevalier%
\thanks{S. Rafiei and S. Chevalier are with the Department of Electrical and Biomedical Engineering, University of Vermont, Burlington, VT, USA (e-mail: \{srafiei, schevali\}@uvm.edu).}}

\ifarxiv\markboth{}{Rafiei and Chevalier: ReCALL, Certified Lower Bounds on AC Optimal Power Flow Across Load Profiles}\else\markboth{IEEE Transactions on Power Systems}{Rafiei and Chevalier: ReCALL, Certified Lower Bounds on AC Optimal Power Flow Across Load Profiles}\fi

\maketitle

\begin{abstract}
Power system studies solve ACOPF at thousands of operating points. The second-order cone relaxation gives a lower bound that shows how far a dispatch can be from optimal and is used in branch-and-bound, bound tightening, and many other applications. This bound needs a solve at every point, which is slow on large networks, and the value a solver reports may be unattainable even when it flags optimality. This paper makes the bound certified and reusable. We propose a closed-form certificate that turns any dual multipliers, converged or not, into a rounding-safe lower bound. Applied to nine solvers on 24 large PGLib cases, our bound proves that many reported costs are unattainable, including MOSEK's on 23 of the 24. For fixed multipliers, our certificate is affine in the load, so a pool of stored multipliers can bound every load without a solve. Mixing the stored multipliers tightens this bound in under a millisecond per load on one core. On a year of real hourly loads on large networks, pools built from other sampled loads bound every hour with mean gaps of at most 0.0045\%. The full year of load data can be bounded 38 to 110 times faster than directly solving every hour. Pools also reach mean gaps more than 300 times smaller than learned dual proxies and screen scenarios with no false certification. Stored multipliers also prove scenarios infeasible in microseconds, without a solve.
\end{abstract}


\section{Introduction}
\label{sec:intro}

\IEEEPARstart{E}{lectricity} demand is growing faster than it has in decades. Data centers used about 4.4\% of U.S. electricity in 2023 and may use 6.7\% to 12\% by 2028 \cite{lbnl2024}. The North American Electric Reliability Corporation (NERC) forecasts the fastest growth in peak demand since it began tracking in 1995, driven mainly by data centers, and notes that these loads make demand forecasts more volatile \cite{nerc2025ltra}. Operation and planning studies must therefore evaluate many more load profiles, such as every hour of a year or every scenario of a study, and repeat them as forecasts change. Solving ACOPF for each profile is costly on large networks.

Given the cost of a feasible dispatch, global lower bounds on the cost of ACOPF quantify how far that dispatch can be from the optimum. The second-order cone (SOC) relaxation, which relaxes the products of bus voltages to rotated SOCs and keeps the network constraints linear, is a widely used source of such bounds and can also underlie spatial branch-and-bound and bound tightening for ACOPF \cite{kocuk2018} and global optimization for AC unit commitment \cite{liu2019}. It originates from Jabr's conic formulation for radial networks \cite{jabr2006} and was applied in branch-flow form by Farivar and Low \cite{farivar2013,farivar2013b}. %
Quadratic convex (QC), strengthened SOC, semidefinite (SDP) and moment relaxations are tighter but more expensive to solve \cite{coffrin2016qc,kocuk2016,lavaei2012,molzahn2019}. %
SDP relaxations have certified global optimality to within 1\% on PGLib-OPF cases \cite{pglib} of up to 19,402 buses \cite{wang2022}; a single solve of this case, however, took more than ten hours \cite{wang2022}. The SOC relaxation therefore remains the practical choice when many operating points must be evaluated, provided its values are fast, robust and valid.

When using the SOC relaxation for bounding, the first challenge is that a reported relaxation objective is not necessarily a valid lower bound. Each solver stops when its own optimality and feasibility measures fall below tolerances, or when it reaches an iteration limit or stalls. Approximate dual feasibility and floating-point error can then invalidate weak-duality conclusions drawn from that number alone. Bienstock and Villagra \cite{bienstock2024} report Jabr-relaxation values from three solvers that agree to only two or three significant digits on large instances. They also note that a dual solution that is only approximately feasible can give an invalid lower bound. Verified linear and conic optimization addresses this in general: for a given program, it post-processes an approximate solution with interval arithmetic to obtain either a rigorous bound on the optimal value or a certificate of infeasibility \cite{guilbeau2017,jansson2007,jansson2008,vsdp2012}. %
It does not use the structure of the relaxation, and to our knowledge it has not been used to check the values that solvers report for the SOC relaxation of large networks.

The second challenge is volume, since a study may need bounds at thousands of operating points. Many recent strategies have exploited machine learning to quickly approximate the solution to conic OPF problems. Dual Conic Proxies (DCP) \cite{qiu2024} %
predicts selected dual variables and completes the others to reach a feasible dual point.
DCP has been extended to the SDP relaxation, on systems of up to 500 buses \cite{qiu2025sdp}. These methods use self-supervised training and do not require optimal-solution labels. Self-certifying proxies \cite{klamkin2025} combine feasible primal and dual predictions for economic dispatch with solver fallback when the certified gap exceeds a prescribed threshold. Verification methods bound the worst-case performance of a fixed proxy over a region of loads \cite{venzke2020,chen2024}, but they do not provide a lower bound on the optimal cost at each new load. %

An alternative that needs no training is to reuse information from solved instances, which has a long history. Multiparametric programming partitions the load space into critical regions, which has been used to forecast DC-OPF prices and congestion \cite{ji2017}. Precomputed cuts and variable bounds can accelerate related ACOPF instances \cite{bienstock2024,bienstock2025,an2026}. Kelley's cutting-plane method, Benders decomposition and stochastic dual dynamic programming build affine lower bounds on a convex function, in the latter two a value function \cite{kelley1960,benders1962,kiszka2024}. Misra et al. \cite{misra2022} observe that on most of their test systems, fewer than ten active-constraint sets cover nearly all instances. %
Rosemberg et al. \cite{rosemberg2024} use the maximum of affine functions from stored optimal dual solutions as a lower envelope in their analysis, although the prediction of their input-convex network is not itself a lower bound. The affine constructions among these take the stored multipliers to be exact, and they do not make the resulting bounds rigorous for the inexact multipliers that solvers return. %

\begin{figure}[t]
\centering
\definecolor{ovmaroon}{RGB}{122,31,43}\definecolor{ovdk}{RGB}{34,34,34}\definecolor{ovgr}{RGB}{122,122,122}%
\footnotesize
\begin{tikzpicture}[x=1mm, y=1mm,
  box/.style={draw, thick, rounded corners=1.5pt, align=center, inner sep=2pt, minimum height=13mm, text width=24mm},
  arr/.style={-{Latex[length=1.6mm]}, semithick, ovdk}]
\node[box, draw=ovgr, fill=white] (a) at (0,0) {Solve the SOC\\ relaxation at\\ sampled loads\\ (Alg.~\ref{alg:greedy})};
\node[box, draw=ovmaroon, fill=ovmaroon!9] (b) at (31,0) {Store multipliers\\ as affine bounds,\\ and pair-mixing\\ lifts (Alg.~\ref{alg:mix})};
\node[box, draw=ovdk, fill=black!8] (c) at (62,0) {Bound a new load\\ by the best stored\\ or mixed multiplier,\\ no solve};
\draw[arr] (a) -- (b);
\draw[arr] (b) -- (c);
\node[anchor=south, font=\footnotesize\bfseries, text=ovdk] at ($(a.north)!0.5!(b.north)+(0,1)$) {Offline, once};
\node[anchor=south, font=\footnotesize\bfseries, text=ovdk] at ($(c.north)+(0,1)$) {Online, per load};
\end{tikzpicture}
\caption{Overview of ReCALL. Offline, solves at sampled loads give multipliers, each an affine lower bound in the load, and a table of the lifts from mixing pairs of them. Online, the bound at a new load is the largest of these bounds and their mixtures, with no solve.}
\label{fig:overview}
\end{figure}
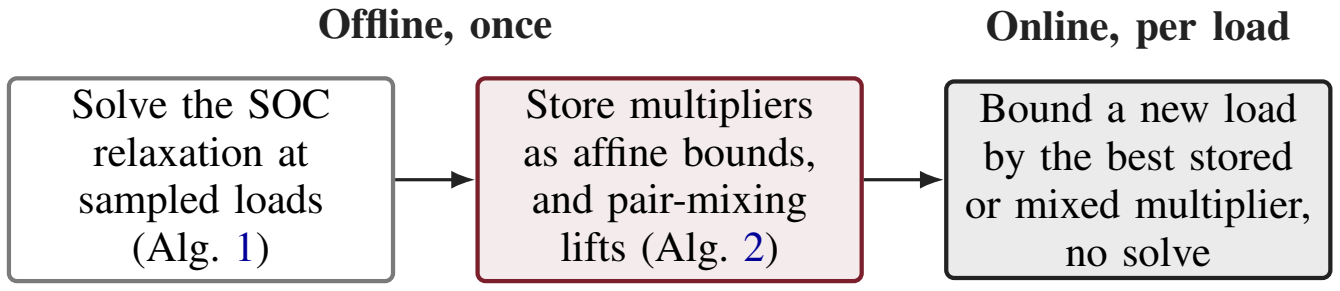

This paper overcomes both the validity and volume problems for repeated solves of the SOC relaxation. Building on the tightness of the dual cones of the conic relaxation \cite{atd2026}, we express the dual bound as a box-minimized Lagrangian certificate. When the network data and a common valid box (e.g., voltage or flow limits) on the primal variables are fixed, the load enters the relaxation only through the right-hand side of the equality constraints. For a fixed vector of multipliers, the certificate is therefore an affine function of the load. We construct a dual cut ``pool'' to store these affine functions for finitely many multiplier vectors, and we return their maximum at each new load (see \Cref{fig:overview}). Each stored function can be interpreted as a Benders optimality cut in the load. Classical cuts require exactly dual-feasible multipliers. Ours, however, are valid for any multipliers, and their supremum over all multipliers equals the relaxation's value. Unlike classical cuts, they also improve when the stored multipliers are mixed, because the cones are curved. We call the method ReCALL, for Re-Certified Affine Lagrangian Lower bounds, because the stored multipliers are certified again at every new load. The main contributions of this paper are as follows.

\begin{enumerate}
\item We develop a lower-bounding certificate and show that using this certificate, multipliers obtained at one load give a rigorous lower bound on the SOC relaxation at every other load. A pool of stored multipliers therefore bounds any load with no solve and no training.
\item We show that the most useful pool for a given network is set by the few load directions along which the cost curves, not by the number of buses. Mixing the stored multipliers tightens the bound further, by a lift that is computed once for all loads and bounded below in closed form.
\item We certify every hour of a year using realistic data on large networks in seconds from fewer than two hundred offline solves, including the hours on which a solver fails. The gaps are two orders of magnitude smaller than those of learned dual proxies.
\item We extend the certificate to infeasibility. One set of multipliers proves a whole half-space of loads infeasible, so a pool proves infeasible scenarios in microseconds without a solve. The same certificate shows that the solvers often return infeasible points, even under an optimal status. 

\end{enumerate}

The remainder of the paper is organized as follows. \Cref{sec:model} defines the relaxation and its canonical conic form. \Cref{sec:cert} derives the certificate, while \Cref{sec:library} develops the dual cut pool and its uses. \Cref{sec:results} reports the numerical results, and \Cref{sec:conclusion} concludes.

\section{Problem Setting}
\label{sec:model}

We consider ACOPF on a network with bus set $\N$ and generator set $\G$, and let $\Lb$ be the set of bus pairs $\ell=(i,j)$ joined by at least one branch. Generator $g\in\G$ has active and reactive outputs $p_g,q_g$ and cost $\alpha_gp_g^2+\beta_gp_g+\gamma_g$ with $\alpha_g\ge0$. ACOPF minimizes the total cost subject to nodal power balance, Ohm's law, voltage and generation limits, and the thermal limit $|S_e|\le r_e$ at each end $e\in\E=\E^{\mathrm s}\cup\E^{\mathrm r}$ of a rated branch, with sending ends in $\E^{\mathrm s}$ and receiving ends in $\E^{\mathrm r}$. Here $S_e=P_e+\mathrm jQ_e$ is the flow at end $e$. This paper works with its SOC relaxation, a convex problem whose optimal value is a lower bound on the ACOPF cost.

The Jabr relaxation \cite{jabr2006} writes the flows of the branches between buses $i$ and $j$ in the lifted variables
\begin{equation}\label{eq:lift}
w_i=|V_i|^2,\quad c_\ell=\mathrm{Re}\big(V_iV_j^*\big),\quad s_\ell=\mathrm{Im}\big(V_iV_j^*\big),
\end{equation}
in which the flows are linear. Parallel branches share $c_\ell$ and $s_\ell$. It then replaces the identity $w_iw_j=c_\ell^2+s_\ell^2$ with the inequality $w_iw_j\ge c_\ell^2+s_\ell^2$ and drops the cycle condition on the voltage angles. The inequality is a rotated second-order cone constraint. The SOC and RSOC cones are given by %
\begin{align*}
\Ksoc&:=\big\{(\chi_1,z)\in\R\times\R^2:\, \chi_1\ge\norm{z}\big\},\\
\Krsoc&:=\big\{(\chi_1,\chi_2,z)\in\R_+\times\R_+\times\R^2:\, 2\chi_1\chi_2\ge\norm{z}^2\big\},
\end{align*}
where $\norm{\cdot}$ is the Euclidean norm. Both cones are self-dual \cite{mosekcookbook}. The quadratic cost of generator $g$ is written with an epigraph variable $t_g$, one per generator,
\begin{equation}\label{eq:epi}
t_g\ge\alpha_gp_g^2,\qquad
t_g\in\alpha_g\big[\max\{\lo p_g,0\}^2,\ \max\{\lo p_g^2,\up p_g^2\}\big].
\end{equation}
Collecting the variables in $x=\mathrm{vec}(t,\,p,\,q,\,P,\,Q,\,w,\,c,\,s)\in\R^n$ and setting $m:=\mathrm{vec}(\mathbf 1,\beta,0)$, the cost is linear in $x$,
\begin{equation}\label{eq:m}
f(x)=m^\T x+\gamma,\qquad \gamma:=\textstyle\sum_{g\in\G}\gamma_g.
\end{equation}
The relaxation now reads
\begin{subequations}\label{eq:P}
\begin{align}
v(b):=\min_{x\in\X}\ & f(x) \label{eq:P-obj}\\
\text{s.t.}\ \ & Ax+b=0 && \lambda\\
& Cx+d\le0 &&\mu, \label{eq:P-eq}\\
& (r_e,P_e,Q_e)\in\Ksoc && \dt_e,\ \ e\in\E, \label{eq:P-line}\\
& (\tfrac12w_i,w_j,c_\ell,s_\ell)\in\Krsoc && \dt_\ell,\ \ \ell\in\Lb, \label{eq:P-jabr}\\
& (\tfrac12,t_g,\sqrt{\alpha_g}\,p_g)\in\Krsoc &&\dt_g,\ \ g\in\G, \label{eq:P-cost}
\end{align}
\end{subequations}
where $\X=[\lo x,\up x]$ is a primal variable bounding box and each constraint is followed by its multiplier, with
\begin{equation}\label{eq:dtilde}
\begin{gathered}
\dt_e=(d_{e,1},d_e),\qquad
\dt_\ell=(d_{v_1,\ell},d_{v_2,\ell},d_{v,\ell}),\\
\dt_g=(d_{t_1,g},d_{t_2,g},d_{t,g}).
\end{gathered}
\end{equation}
We stack the arguments of the cones \eqref{eq:P-line}--\eqref{eq:P-cost} as $u(x)=Fx+u_0$, affine in $x$, and their multipliers as $\dt$. We use the constraint set of PowerModels' \texttt{SOCWRConicPowerModel} \cite{coffrin2018}, which writes the cost as in \eqref{eq:P-cost} and also bounds $c_\ell$ and $s_\ell$ through the voltage and angle-difference limits.

This paper studies how the optimal value of \eqref{eq:P} changes with the load. The equality rows contain nodal balance and Ohm's law, and the load enters only the nodal balance. Hence
\begin{equation}\label{eq:b}
b=(p^d,\,q^d,\,0),\qquad \lambda^\T b=\lambda_P^\T p^d+\lambda_Q^\T q^d
\end{equation}
for any vector $\lambda$ of equality dual multipliers, where $p^d,q^d$ are the nodal active and reactive loads. All other data $(A,C,d,F,u_0,\lo x,\up x,m,\gamma)$ are fixed, and $v(b)=+\infty$ when \eqref{eq:P} is infeasible. 

\begin{assumption}\label{ass:box}
The bounds $\lo x,\up x$ are finite and the same for every load considered. Every ACOPF-feasible point at every load, written in the variables $x$, lies in $\X$. %
\end{assumption}

The relaxation can also be written in branch-flow form \cite{farivar2013,farivar2013b}, which has the same optimal value \cite{bose2015} and also satisfies \Cref{ass:box}, so the results of this paper apply to it unchanged.

\section{The Dual Certificate}
\label{sec:cert}
This section turns any multipliers of \eqref{eq:P}, optimal or not, into a lower bound on $v(b)$.

\subsection{A box-constrained Lagrangian bound}
Consider the Lagrangian of \eqref{eq:P}, where the box constraint on $x$ is kept:
\begin{align}\label{eq:lagr}
\mathcal L(x,y;b):={}&m^\T x+\gamma+\lambda^\T(Ax+b)+\mu^\T(Cx+d)\nonumber\\
&-\dt^\T (Fx+u_0).
\end{align}
The cost of \eqref{eq:P} is linear in $x$ by \eqref{eq:m}, so the Lagrangian is affine in $x$ and its minimum over the box has a closed-form solution. %
Each cone is self-dual, so each multiplier tuple lies in the cone of its constraint, and the multipliers $y=(\lambda,\mu,\dt)$ range over
\begin{equation}\label{eq:Y}
\begin{aligned}
\Y:=\big\{y:\ &\mu\ge0;\ \dt_e\in\Ksoc,\ e\in\E;\\
&\dt_\ell\in\Krsoc,\ \ell\in\Lb;\ \dt_g\in\Krsoc,\ g\in\G\big\}.
\end{aligned}
\end{equation}
We write the gradient $\rho:=\nabla_x\mathcal L=m+A^\T\lambda+C^\T\mu-F^\T\dt$ and $\rho^\pm:=\max(\pm\rho,0)$ for the positive and negative parts, taken componentwise. By weak duality, for any $y\in\Y$, with $\mathcal L(0,y;b)=\gamma+\lambda^\T b+\mu^\T d-\dt^\T u_0$,
\begin{align}\label{eq:weak}
v(b)\ \ge\ \min_{x\in\X}\;\mathcal L(x,y;b)&=\mathcal L(0,y;b)+\textstyle\sum_{i=1}^n\big(\lo x_i\rho_i^+-\up x_i\rho_i^-\big)\nonumber\\
&=\mathcal L(0,y;b)+\tfrac12\rho^\T(\lo x+\up x)\nonumber\\
&\quad-\tfrac12|\rho|^\T(\up x-\lo x).
\end{align}
The last term is the dual-norm penalty \cite{atd2026}. The minimizer sets each $x_i$ to the box bound that minimizes $\rho_i x_i$, so \eqref{eq:weak} holds for every $y\in\Y$ without requiring $\rho=0$. In other words, the multipliers need not satisfy stationarity, which the usual dual requires exactly, and solvers meet only to a tolerance.

\subsection{Tight cone multipliers}
Each of $d_{e,1}$, $d_{v_1,\ell}$ and $d_{t_1,g}$ multiplies the first entry of its cone in \eqref{eq:P}, namely $r_e$, $\tfrac12w_i$ or $\tfrac12$, each nonnegative on $\X$. Lowering each raises $\mathcal L$ on $\X$, so the best choice is the smallest value in its cone, which is the \emph{tight value},
\begin{subequations}\label{eq:tight}
\begin{align}
d^{\star}_{e,1} & =\norm{d_{e}},\\
d^{\star}_{v_{1},\ell} & =\left\{ \begin{array}{@{}l@{\ \ }l@{}}
\frac{\norm{d_{v,\ell}}^{2}}{2d_{v_{2},\ell}}, & d_{v_{2},\ell}>0\\[2pt]
0, & d_{v_{2},\ell}=0
\end{array}\right.,\\
d^{\star}_{t_{1},g} & =\left\{ \begin{array}{@{}l@{\ \ }l@{}}
\frac{d_{t,g}^{2}}{2d_{t_{2},g}}, & d_{t_{2},g}>0\\[2pt]
0, & d_{t_{2},g}=0.
\end{array}\right.
\end{align}
\end{subequations}
At an optimal dual, the cone multipliers take these values by complementary slackness \cite{atd2026}.

\subsection{The certificate}
\label{sec:cert-def}
We combine \eqref{eq:weak} and \eqref{eq:tight} into a certificate and show that it is a valid and exact lower bound on $v(b)$.

\begin{definition}\label{def:cert}
For $y\in\Y$, let $y^\star$ be $y$ with $d_{e,1}$, $d_{v_1,\ell}$ and $d_{t_1,g}$ replaced by their tight values \eqref{eq:tight}, with multipliers $\dt^\star$, and let $\rho(y):=m+A^\T\lambda+C^\T\mu-F^\T\dt^\star$ be the gradient of $\mathcal L(\cdot,y^\star;b)$. The certificate is
\begin{align}\label{eq:cert}
\cert(y;b):={}&\min_{x\in\X}\;\mathcal L(x,y^\star;b)=\lambda^\T b+\kappa(y),\nonumber\\
\kappa(y):={}&\gamma+\mu^\T d-\dt^{\star\T}u_0\nonumber\\
&+\textstyle\sum_{i=1}^n\big(\lo x_i\,\rho_i(y)^+-\up x_i\,\rho_i(y)^-\big).
\end{align}
\end{definition}
By \eqref{eq:weak} and \eqref{eq:tight},
\begin{equation}\label{eq:valid}
\cert(y;b)\le v(b)\qquad\forall\,y\in\Y.
\end{equation}

\begin{theorem}[Exactness]\label{thm:cert}
Let \Cref{ass:box} hold. For every load $b$, $\sup_{y\in\Y}\cert(y;b)=v(b)$, and both sides are $+\infty$ exactly when \eqref{eq:P} is infeasible.
\end{theorem}
\begin{IEEEproof}
By \eqref{eq:tight} and \eqref{eq:valid},
\begin{equation*}
\sup_{y\in\Y}\min_{x\in\X}\mathcal L(x,y;b)\le\sup_{y\in\Y}\cert(y;b)\le v(b).
\end{equation*}
The left side equals $\min_{x\in\X}\sup_{y\in\Y}\mathcal L(x,y;b)=v(b)$ \cite{sion1958}, with no constraint qualification, since $\X$ is a box with finite bounds and $\mathcal L$ is affine in $x$ and in $y$.
\end{IEEEproof}

Three consequences of \eqref{eq:valid} and \Cref{thm:cert} are used later. First, $v$ is the supremum of the affine functions $\cert(y;\cdot)$ and is therefore convex in the load. Second, a certificate exposes infeasible points, since for any $x\in\R^n$ and $y\in\Y$,
\begin{equation}\label{eq:infeas}
f(x)<\cert(y;b)\ \Rightarrow\ x\ \text{is infeasible at } b.
\end{equation}
Third, with zero cost ($m=0$, $\gamma=0$), the value of \eqref{eq:P} is $0$ at a load where it is feasible and $+\infty$ otherwise. Writing $\Phi_0$ for the certificate of this zero-cost problem, \eqref{eq:valid} gives, for any $y\in\Y$,
\begin{equation}\label{eq:infload}
\Phi_0(y;b)>0\ \Rightarrow\ \eqref{eq:P}\ \text{is infeasible at } b.
\end{equation}
\Cref{thm:cert} guarantees the existence of such a $y$ at every infeasible load. Since $\Phi_0(y;\cdot)$ is affine, one $y$ proves infeasibility on an open half-space of loads. We call the boundary of that half-space, where $\Phi_0(y;\cdot)=0$, the \emph{fence} of $y$. A solver only supplies candidate multipliers, and the proof is the rounding-safe check $\Phi_0(y;b)>0$, whatever status the solver reports. A certificate obtained far outside the set $\mathcal F$ of loads at which \eqref{eq:P} is feasible can leave a band of infeasible loads unproved between its fence and $\mathcal F$. With $\Phi_0(y;b)=\kappa_0+\lambda^\T b$, scaling that load to $tb$ crosses the fence at $t^\star=-\kappa_0/(\lambda^\T b)<1$. Solving \eqref{eq:P} at $t^\star b$ gives new multipliers, whose fence lies closer to $\mathcal F$ when they prove $t^\star b$ infeasible. If that solve returns a feasible point instead, $\mathcal F$ reaches the fence along this scaling.

\subsection{Computation}
\label{sec:compute}
In practice, the certificate is evaluated at the multipliers a program returns. For a solver, $(\hat\lambda,\hat\mu,\hat{\dt})$ are mapped to the convention of \eqref{eq:P} as in Appendix~\ref{app:cone}. They may violate the sign and cone conditions of $\Y$ slightly, so the entries that $\cert$ reads are first repaired by
\begin{equation}\label{eq:repair}
\begin{gathered}
y=\big(\hat\lambda,\ \hat\mu^+,\ \hat d_e,\ \hat d_{v_2}^+,\ \hat d_v,\ \hat d_{t_2}^+,\ \hat d_t\big),\\
\hat d_{v,\ell}:=0\ \text{if}\ \hat d_{v_2,\ell}\le0,\qquad \hat d_{t,g}:=0\ \text{if}\ \hat d_{t_2,g}\le0.
\end{gathered}
\end{equation}
That is, the negative parts of $\mu$, $d_{v_2}$ and $d_{t_2}$ are set to zero, and $d_{v,\ell}$, $d_{t,g}$ are set to zero where $d_{v_2,\ell}$, $d_{t_2,g}$ are not positive. The tight values \eqref{eq:tight} then put every cone on its boundary, so $y^\star\in\Y$. Evaluating \eqref{eq:cert} takes one sparse matrix-vector product, for $\rho(y)$, and closed-form operations per cone and per variable.

The evaluation is in double precision, rounding every operation in the safe direction \cite{neumaier2004,jansson2007,jansson2008}. A tight value computed in floating point can land just outside its cone, which would void \eqref{eq:weak}, so each tight value is nudged into its cone and the cone inequality is checked with safe rounding\ifarxiv{} (Appendix~\ref{app:cone})\fi. Each multiplier then lies in its cone in exact arithmetic.

\section{Lagrangian Envelopes Across Loads}
\label{sec:library}
\Cref{sec:cert} bounds $v$ at one load from one multiplier. This section bounds $v$ at every load from a fixed set of stored multipliers, a \emph{pool}, whose certificates form a \emph{Lagrangian envelope}.

\subsection{A cut valid at every load}
For fixed $y\in\Y$, the load enters \eqref{eq:cert} only through $\lambda^\T b$, so $b\ \mapsto\ \cert(y;b)=\kappa(y)+\lambda^\T b$
is affine, with slope $\lambda$ and intercept $\kappa(y)$. With the box fixed across loads (\Cref{ass:box}), a multiplier obtained at one load is therefore admissible at every other, and \eqref{eq:valid} bounds $v(b)$ with it. Only the tightness changes with the load. Let $y_k=(\lambda_k,\mu_k,\dt_k)$ be obtained at a load $b_k$ with $v(b_k)<\infty$, and let $\varepsilon_k:=v(b_k)-\cert(y_k;b_k)\ge0$ be its gap there. Then, for every $b$,
\begin{equation}\label{eq:support}
\cert(y_k;b)=v(b_k)-\varepsilon_k+\lambda_k^\T(b-b_k)\ \le\ v(b).
\end{equation}
Thus $\lambda_k$ is an $\varepsilon_k$-subgradient of $v$ at $b_k$, and a subgradient if $\varepsilon_k=0$.

\subsection{The envelope and its gap}
\label{sec:lib-gap}
One cut is tight only near its own load, so a pool stores $K$ multipliers $y_1,\dots,y_K\in\Y$ through their coefficients $(\kappa_k,\lambda_k)$, with $\kappa_k:=\kappa(y_k)$ and $k\in[K]:=\{1,\dots,K\}$, and its envelope bounds each load by the largest of their cuts, which we call its \emph{pieces},
\begin{equation}\label{eq:lib}
\lib(b):=\max_{k\in[K]}\big(\kappa_k+\lambda_k^\T b\big).
\end{equation}

\begin{figure}[b]
\centering
\begin{minipage}[c]{0.46\columnwidth}
\centering
\includegraphics[width=\linewidth]{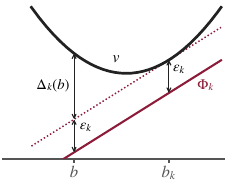}
\end{minipage}\hfill
\begin{minipage}[c]{0.5\columnwidth}
\caption{Illustration of \eqref{eq:gapid}. A piece obtained at $b_k$ lies $\varepsilon_k$ below $v$ there. At another load $b$, its gap is $\varepsilon_k$ plus $\Delta_k(b)$, measured from the dotted line $v(b_k)+\lambda_k^\T(b-b_k)$.}
\label{fig:epsdelta}
\end{minipage}
\end{figure}

A pool is more useful the closer its envelope stays to $v$ at the loads it bounds. By \eqref{eq:support}, each piece lies below $v$, so $\lib\le v$, and at every load $b$
\begin{equation}\label{eq:gapid}
v(b)-\lib(b)=\min_{k\in[K]}\big[\varepsilon_k+\Delta_k(b)\big],
\end{equation}
where $\Delta_k(b):=v(b)-v(b_k)-\lambda_k^\T(b-b_k)$, illustrated in \Cref{fig:epsdelta}. We call $\varepsilon_k+\Delta_k(b)$ the \emph{remainder} of piece $k$ at $b$.

\begin{figure}[t]
\centering
\includegraphics[width=\columnwidth]{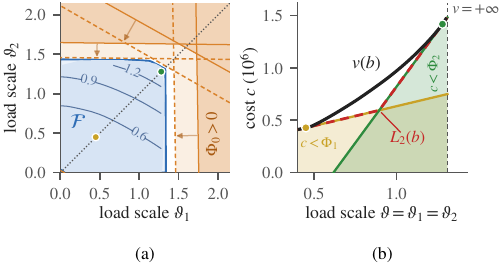}
\caption{case2000\_goc. (a) Loads of area 1 scaled by $\vartheta_1$ and of areas 2 and 3 by $\vartheta_2$. $\mathcal F$ (blue) lies between the hull of loads proved feasible and the edge beyond which every load is proved infeasible. Orange lines are infeasibility certificates, with $\Phi_0>0$ on the shaded side. Certificates from far loads give the dark shading, and two fence solves add the light shading (dashed). Contours give the cost in $10^6$. (b) Along the diagonal of (a), $v$, the pieces $\Phi_k:=\Phi(y_k;b)$ from the marked loads, and their envelope $L_2$. Shaded, costs below a piece, which \eqref{eq:infeas} proves unattainable.}
\label{fig:vslice}
\end{figure}

When $\varepsilon_k=0$, $\Delta_k(b)$ is the linearization error of $v$ at $b_k$. The gap at $b$ between $v$ and its supporting affine function at $b_k$, also called the Bregman divergence \cite{bregman1967}, vanishes at $b_k$ and grows with the curvature of $v$ between $b_k$ and $b$. The envelope gap at a load is therefore the smallest remainder over the stored pieces. Unlike the cuts of Kelley's and Benders' methods, the pieces here come from inexact multipliers made valid by \eqref{eq:valid}, and the envelope is a standalone bound across operating points rather than part of one optimization. Evaluating $\lib$ costs $K$ inner products of length $2|\N|$, over the entries $\lambda_P,\lambda_Q$ of \eqref{eq:b}. \Cref{fig:vslice}b shows two pieces of case2000\_goc and their envelope along one load direction, with the costs that \eqref{eq:infeas} proves unattainable shaded, and \Cref{fig:vslice}a shows the infeasibility certificates \eqref{eq:infload} on the same network.

\emph{Construction.} A pool is built from solves at sample loads $b_s$, each giving $y_s$ and its bound $\phi_s:=\cert(y_s;b_s)$. While the pool could be filled with an unbounded number of samples, we seek to identify a small subset of critical samples whose multipliers generalize well to unseen loads. \Cref{alg:greedy} decides how many samples to solve, which is the costly step. It solves them in batches $\mathcal Q$, one load per core. Before a batch joins the sample set $\Sm$, the envelope $L_{\mathcal P}$ of a greedy pool $\mathcal P$ is evaluated at its loads. The pool has not seen them, so the resulting gap $\hat r$ estimates the gap at new loads at no extra cost. Greedy selection then adds the sample in $\Sm$ at which the envelope is relatively furthest below that sample's own bound, starting from the dual of the base case, until every sample in $\Sm$ is within the target $\tau$. Solving stops once a batch is within $\tau$, and the pool keeps every solved sample, since more pieces never lower \eqref{eq:lib}. $\mathcal P$ thus serves only the stopping test. Since $\mathcal P$ holds only some of the solved pieces, $L_{\mathcal P}$ lies below the envelope of all of them, so the pool meets the target whenever $\mathcal P$ does. The target thus sets the number of solves and with it $K$, and a held-out gap that stops decreasing marks a floor. Validity depends neither on the sampling distribution nor on when the algorithm stops. Only tightness depends on them.

\begin{algorithm}[t]
\caption{Pool construction with target gap}\label{alg:greedy}
\KwIn{load sampler; base dual $y_0$; target relative gap $\tau$; $L_{\mathcal P}:=\max_{y\in\mathcal P}\cert(y;\cdot)$, $r_s(\mathcal P):=\big(\phi_s-L_{\mathcal P}(b_s)\big)/|\phi_s|$}
$\mathcal P\leftarrow\{y_0\}$, $\Sm\leftarrow\emptyset$\;
\Repeat{$\hat r\le\tau$ or the budget of solves is spent}{
  solve at a batch $\mathcal Q$ of new loads $b_s$, giving $y_s$ and $\phi_s:=\cert(y_s;b_s)$\;
  $\hat r\leftarrow\max_{s\in\mathcal Q}r_s(\mathcal P)$\tcp*{held-out gap}
  $\Sm\leftarrow\Sm\cup\mathcal Q$\;
  \While{$\max_{s\in\Sm}r_s(\mathcal P)>\tau$}{
    $\mathcal P\leftarrow\mathcal P\cup\{y_{s^\star}\}$, $s^\star\in\argmax_{s\in\Sm}r_s(\mathcal P)$\tcp*{used only in the test}
  }
}
\KwOut{$\{y_1,\dots,y_K\}:=\{y_0\}\cup\{y_s\}_{s\in\Sm}$ and $\lib$}
\end{algorithm}

\subsection{Mixing stored multipliers}
\label{sec:mix}
The envelope uses each stored multiplier on its own, but their mixtures are admissible too. Let
\[
\Theta_K:=\Big\{\theta\in\R^K_{+}:\ \sum_{k\in[K]}\theta_k=1\Big\},\qquad y(\theta):=\sum_{k\in[K]}\theta_k\,y_k,
\]
and let $e_k\in\Theta_K$ be the $k^{\rm th}$ unit vector. We call $y(\theta)$ the \emph{mixture} of the stored multipliers with weights $\theta$. Since $\Y$ in \eqref{eq:Y} is convex, every mixture lies in $\Y$. The set of all mixtures is the convex hull of the stored multipliers, the smallest convex set that contains them \cite{boyd2004},
\begin{equation}\label{eq:hull}
\{\,y(\theta):\theta\in\Theta_K\,\}=\operatorname{conv}\{y_k\}_{k\in[K]}\subseteq\Y,
\end{equation}
and \eqref{eq:valid} holds for every $y(\theta)$ at every load. The \emph{mixed envelope} is defined as
\begin{equation}\label{eq:mix}
\lib^{\mathrm{mix}}(b):=\max_{\theta\in\Theta_K}\cert\big(y(\theta);b\big).
\end{equation}
It is convex in $b$, and
\begin{equation}\label{eq:mixorder}
\lib(b)\ \le\ \lib^{\mathrm{mix}}(b)\ \le\ v(b).
\end{equation}
The left inequality holds because each vertex $\theta=e_k$ of $\Theta_K$ gives $y(e_k)=y_k$, so the maximum in \eqref{eq:mix} includes every stored piece. The right one follows from \eqref{eq:hull} and \eqref{eq:valid}.

Let
\begin{equation}\label{eq:pair}
J(\theta):=\cert\big(y(\theta);b\big)-\textstyle\sum_{k\in[K]}\theta_k\,\cert(y_k;b)
\end{equation}
be the \emph{mixing lift}, by which a mixture's piece rises above the weighted average of its pieces. The load multiplier $\lambda$ is a block of $y$, so $y(\theta)$ has $\lambda(\theta)=\sum_k\theta_k\lambda_k$, and by \eqref{eq:cert}
\begin{align*}
\cert\big(y(\theta);b\big)&=\kappa\big(y(\theta)\big)+\textstyle\sum_k\theta_k\lambda_k^\T b,\\
\textstyle\sum_k\theta_k\cert(y_k;b)&=\textstyle\sum_k\theta_k\kappa_k+\sum_k\theta_k\lambda_k^\T b.
\end{align*}
The terms in $b$ cancel in \eqref{eq:pair}, so
\begin{equation}\label{eq:Jkappa}
J(\theta)=\kappa\big(y(\theta)\big)-\textstyle\sum_k\theta_k\kappa_k,
\end{equation}
which does not depend on the load. Maximizing \eqref{eq:mix} over all of $\Theta_K$ would still require an optimization at each load. \Cref{alg:mix} instead mixes just \textit{two} pieces $i<j$ at a time, with steps $\nu$ in a finite set $\mathcal V\subset(0,1)$. With $y_{ij}(\nu):=(1-\nu)\,y_i+\nu\,y_j$, \eqref{eq:Jkappa} gives the lift of each pair, tabulated once and rounded down,
\begin{equation}\label{eq:Jij}
J_{ij}(\nu)=\kappa\big(y_{ij}(\nu)\big)-(1-\nu)\,\kappa_i-\nu\,\kappa_j.
\end{equation}
By \eqref{eq:Jkappa}, the piece of $y_{ij}(\nu)$ is $(1-\nu)\Phi_i+\nu\Phi_j+J_{ij}(\nu)$, with $\Phi_k:=\kappa_k+\lambda_k^\T b$ and, say, $\Phi_i\ge\Phi_j$. It raises $\lib$ only if it exceeds both its larger piece and $\lib$, that is, only if
\begin{equation*}
\Phi_i-\Phi_j<J_{ij}(\nu)/\nu\quad\text{and}\quad \lib-\Phi_i<J_{ij}(\nu).
\end{equation*}
Adding the two, both pieces lie within $J_{ij}(\nu)(1+1/\nu)$ of $\lib$ at that load. The table is built only for these \emph{neighbor pairs}, two pieces that are among the $m$ largest together at some load of a set $\mathcal B$ drawn from the sampler, solved or not. At each load, \cref{alg:mix} scans the table with safe rounding, and its value lies between $\lib(b)$ and $\lib^{\mathrm{mix}}(b)$.

\begin{algorithm}[t]
\caption{Mixed pool with a pair table}\label{alg:mix}
\KwIn{multipliers $y_1,\dots,y_K$; sample loads $\mathcal B$ from the sampler; number of top pieces $m$; finite steps $\mathcal V\subset(0,1)$} \tcp{offline, once per pool}
$\mathcal N\leftarrow\emptyset$\;
\For{$\beta\in\mathcal B$}{
  $T\leftarrow$ indices of the $m$ largest $\kappa_k+\lambda_k^\T \beta$, $k\in[K]$\;
  $\mathcal N\leftarrow\mathcal N\cup\{(i,j):\ i,j\in T,\ i<j\}$\;
}
\For{$(i,j)\in\mathcal N$, $\nu\in\mathcal V$}{
  store $J_{ij}(\nu)$ of \eqref{eq:Jij}, rounded down\;
}
\tcp{online, at a new load $b$}
$\Phi_k\leftarrow\kappa_k+\lambda_k^\T b$, $k\in[K]$\;
\For{$(i,j)\in\mathcal N$, $\nu\in\mathcal V$}{
  $\Phi_{ij}(\nu)\leftarrow(1-\nu)\Phi_i+\nu\Phi_j+J_{ij}(\nu)$\;
}
\KwOut{$\max\big\{\max_{k}\Phi_k,\ \max_{(i,j),\,\nu}\Phi_{ij}(\nu)\big\}$}
\end{algorithm}

The mixing lift in \eqref{eq:Jkappa} arises from the nonlinear dependence of $\kappa$ on the multipliers. To quantify the contributions of these nonlinear terms, we introduce $\Upsilon(\theta)$, a lower bound on $J(\theta)$. Each of its four components measures how much one nonlinear term of $\kappa$ in \eqref{eq:cert} rises at the mixture above its weighted average, for the generator cost cones, the line cones, the box term and the Jabr cones, as derived in Appendix~\ref{app:mixproof},
\begin{equation}\label{eq:ups}
\Upsilon(\theta)=\Upsilon_{\mathrm{cost}}+\Upsilon_{\mathrm{line}}+\Upsilon_{\mathrm{box}}+\Upsilon_{\mathrm{cone}}.
\end{equation}
With $\rho_{ik}:=\rho_i(y_k)$, $d^\star_{e,1,k}:=d^\star_{e,1}(y_k)$ and $d^\star_{e,1}(\theta):=d^\star_{e,1}\big(y(\theta)\big)$, and likewise for $d^\star_{v_1,\ell}$ and $d^\star_{t_1,g}$, the components are
\begin{subequations}\label{eq:upsparts}
\begin{align}
\Upsilon_{\mathrm{cost}}&=\tfrac12\textstyle\sum_{g\in\G}\big(\sum_k\theta_kd^\star_{t_1,g,k}-d^\star_{t_1,g}(\theta)\big),\label{eq:ycost}\\
\Upsilon_{\mathrm{line}}&=\textstyle\sum_{e\in\E}r_e\big(\sum_k\theta_kd^\star_{e,1,k}-d^\star_{e,1}(\theta)\big),\label{eq:yline}\\
\Upsilon_{\mathrm{box}}&=\textstyle\sum_i(\up x_i-\lo x_i)\min\big\{\sum_k\theta_k\rho_{ik}^+,\ \sum_k\theta_k\rho_{ik}^-\big\},\label{eq:ybox}\\
\Upsilon_{\mathrm{cone}}&=\textstyle\sum_{\ell=(i,j)\in\Lb}\tfrac12\lo w_i\big(\sum_k\theta_kd^\star_{v_1,\ell,k}\!-\!d^\star_{v_1,\ell}(\theta)\big).\label{eq:ycone}
\end{align}
\end{subequations}
\begin{theorem}[Lower bound on the mixing lift; proof in Appendix~\ref{app:mixproof}]\label{thm:mix}
Under \Cref{ass:box}, $J(\theta)\ge\Upsilon(\theta)\ge0$ for every $\theta\in\Theta_K$, so for every load $b$
\begin{equation}\label{eq:mixgap}
v(b)-\cert\big(y(\theta);b\big)\ \le\ \sum_{k\in[K]}\theta_k\big[\varepsilon_k+\Delta_k(b)\big]-\Upsilon(\theta).
\end{equation}
\end{theorem}
By \eqref{eq:gapid}, $\lib$ falls short of $v(b)$ by the smallest remainder, $\min_k[\varepsilon_k+\Delta_k(b)]$. By \eqref{eq:mixgap}, a mixture falls short by at most the $\theta$-weighted average of the remainders minus $\Upsilon(\theta)$, a sum of Jensen gaps that vanishes when the stored multipliers agree. Let $p_{g,k}$ be the output of generator $g$ at the stored load $b_k$. At optimal multipliers, stationarity in $t_g$ gives $d_{t_2,g,k}=1$ when the box of $t_g$ is inactive, as first shown in \cite{hicss2024}, and complementary slackness gives $d_{t,g,k}=-2\sqrt{\alpha_g}\,p_{g,k}$. Hence $\Upsilon_{\mathrm{cost}}=\sum_{g\in\G}\alpha_g\mathrm{Var}_\theta(p_g)$, with $\mathrm{Var}_\theta(p_g):=\sum_k\theta_kp_{g,k}^2-\big(\sum_k\theta_kp_{g,k}\big)^2$, is the spread of the stored dispatches weighted by the curvature of the costs, so it is large where units with steep costs are redispatched across the stored loads. The other terms read the same way at optimal multipliers. The flow multiplier of a line at its limit points against its flow, so $\Upsilon_{\mathrm{line}}$ grows when a line is congested at stored loads with different flow directions, as when its active flow reverses or its reactive share changes. A stored $\rho_{ik}$ is positive only when $x_i$ sits at its lower bound and negative only at its upper bound, so $\Upsilon_{\mathrm{box}}$ grows when a generator output or a voltage moves from one limit to the other across the stored loads. For a tight Jabr cone, the ratio $d_{v,\ell}/d_{v_2,\ell}$ is set by the voltage ratio and angle difference across branch $\ell$, so $\Upsilon_{\mathrm{cone}}$ grows when these shift between stored loads.

\section{Numerical Results}
\label{sec:results}
The experiments first audit the values that solvers report for the relaxation against the certificate. They then bound annual load series with pools, examine the pool size and the effect of mixing, compare with learned dual proxies, and end with screening. An implementation of the certificate is available in OPFCertify.jl\footnote{\url{https://github.com/srafiei95/OPFCertify.jl}}. 

\subsection{Setup}
\label{sec:res-setup}
All experiments use PowerModels' \texttt{\seqsplit{SOCWRConicPowerModel}} \cite{coffrin2018} on PGLib-OPF v23.07 \cite{pglib}. The networks are from \cite{birchfield2017,fliscounakis2013,josz2016,villella2012,capitanescu2013,snodgrass2021}. The annual run on case10000\_goc and the cost-screening runs use the branch-flow form of \Cref{sec:model}, which has the same optimal value, since interior-point solvers often stall on PowerModels' form at this size. The default solver is Clarabel 0.11 \cite{clarabel} on CPU with tolerances $10^{-8}$. The certificate is implemented in Julia 1.12 with JuMP 1.32 and PowerModels 0.21. It reads the conic program and the solver's multipliers through JuMP, applies \eqref{eq:repair} and evaluates \eqref{eq:cert} with directed rounding (\Cref{sec:compute}).

\emph{Pools.} A pool is built from Clarabel solves at sample loads drawn from the distribution of the experiment, run as 16 parallel processes on 16 cores. Each solved sample contributes a piece $\kappa_k+\lambda_k^\T b$ of \eqref{eq:lib}, from its multipliers repaired by \eqref{eq:repair}. For the year of loads (\Cref{sec:res-year}), \Cref{alg:greedy} with $\tau=5\times10^{-4}$ sets the number of solves, and the pool keeps every solved piece. Elsewhere, a fixed set of samples is solved first, the selection step of \Cref{alg:greedy} (lines 6 and 7) orders the pieces, and the pool of size $K$ is the first $K$ of them. No test load or hour enters the construction. A mixed pool is evaluated with \Cref{alg:mix} over the 15 steps $\mathcal V=\{1/16,\dots,15/16\}$. For the year of loads, $\mathcal N$ uses $m=8$, and $\mathcal B$ holds the solved samples and 5000 further loads from the sampler, which are not solved but only show which pieces lead together. Elsewhere, $\mathcal N$ holds all pairs.

\emph{References and times.} Each test load is solved with the same solver and settings, and $R(b)$ is the certificate of that solve unless a table states otherwise. Then $R(b)\le v(b)$. Loads whose solve fails or is infeasible are left out of the gap statistics, and the pool bounds them regardless. Gaps are relative to $R(b)$,
\begin{equation}\label{eq:gapdef}
\mathrm{gap}(b):=\big(R(b)-L(b)\big)/|R(b)|,
\end{equation}
where $L$ is $\lib$ or the value of \Cref{alg:mix}. Since $R(b)\le v(b)$, \eqref{eq:gapdef} understates the gap to $v(b)$ by $\big(v(b)-R(b)\big)/|R(b)|$, the reference's own shortfall. Times for one core are measured in a single process with BLAS on one thread. They include the pool values and the maximum over pieces. The values are computed in ordinary double precision, within $1.1\times10^{-11}$ (relative) of rigorously rounded ones.

\subsection{Solver outputs audit}
\label{sec:res-audit}
We first check whether the point a solver returns for the relaxation is feasible and whether its reported optimal cost is attainable. Nine solvers were run at default settings with a 3600 s limit on the 24 PGLib cases from 4020 to 78484 buses, and every returned dual was certified. Let $\mathrm{LB}^\star(b)$ be the largest certificate of the multipliers returned by any of these runs or by reruns of seven cases with tighter tolerances or more iterations. By \eqref{eq:infeas}, no feasible point costs less than $\mathrm{LB}^\star$. A returned point is \emph{clean} if it violates no constraint by more than $10^{-6}$ and its cost is within a relative $10^{-6}$ of $\mathrm{LB}^\star$.

\begin{table}[t]
\centering
\caption{Solvers at default settings on 24 PGLib cases.}
\label{tab:audit}
\footnotesize
\setlength{\tabcolsep}{1.4pt}
\begin{tabular}{l l r r r}
\toprule
solver & status & below $\mathrm{LB}^\star$ & infeasible & clean\\
\midrule
MOSEK & slow 21, iter 2, opt 1 & 23 ($5.5\e{-2}$) & 21 (0.12) & 0\\
Gurobi & opt 21, num 3 & 5 ($3.0\e{-5}$) & 19 (0.61) & 2\\
Clarabel & opt 6, almost 12, & 4 ($6.9\e{-5}$) & 11 ($3.6\e{-3}$) & 7\\
 & iter 4, num 2 & & & \\
SCS & opt 21, iter 3 & 23 (0.74) & 24 (1.0) & 0\\
ECOS & iter 17, almost 3, time 4 & 20 (0.64) & 20 (3.6) & 0\\
COSMO & iter 19, time 5 & 17 (4.9) & 18 (2.7) & 0\\
Hypatia & out of memory 23, & -- & -- & --\\
 & error 1 & & & \\
Ipopt/MadNLP$^a$ & local 24 & 23 ($3.9\e{-5}$) & 10 ($1.6\e{-5}$) & 0\\
\bottomrule
\multicolumn{5}{>{\raggedright\arraybackslash}p{0.94\columnwidth}}{$^a$Nonlinear form.}
\end{tabular}
\end{table}

Reported costs are routinely unattainable (\Cref{tab:audit}). The status column counts the terminations each solver reports, optimal (opt), almost optimal (almost), locally solved (local), slow progress (slow), iteration limit (iter), numerical error (num), and time, for nine ECOS and COSMO runs that ran past 3600 s and were ended after 1.7 to 3.5 h. Parentheses give the worst relative error below $\mathrm{LB}^\star$ and the worst violation in p.u. MOSEK reports a cost below $\mathrm{LB}^\star$ on 23 of 24 cases. SCS returns costs up to 74\% too low and flags optimality on 20 of its 23 low costs. Cost and feasibility checks catch different failures. Gurobi's costs are nearly attainable but its points violate constraints, while other points pass a feasibility check at $10^{-6}$ and still report impossible costs. Tighter settings and extended precision do not resolve this in our tests. On seven retested cases with tolerances tightened to $10^{-9}$ or $10^{-10}$ and higher iteration limits, MOSEK still stops with slow progress and a cost below $\mathrm{LB}^\star$, and Gurobi returns no point. In double-double arithmetic with tolerance $10^{-10}$, close to the 128-bit reference of \cite{qiu2024}, Clarabel stops short of that tolerance on 830 of 1497 pegase1354 loads and reports a cost below the certified bound on 615 of them. Across the default runs of \Cref{tab:audit}, the certificate is higher than the solver's reported dual objective on 88 of the 125 runs that return multipliers. On the other 37, the reported value carries no guarantee, and on 9 of them it exceeds $\mathrm{LB}^\star$. The certificate also applies to the local solvers, whose multipliers map to the conic form as in Appendix~\ref{app:cone}. On 6 of the 24 cases, their certificates raise $\mathrm{LB}^\star$, and on every case they prove the solver's own reported cost unattainable by \eqref{eq:infeas}.

\begin{table}[t]
\centering
\caption{Jabr values reported in \cite[Table~6]{bienstock2024}, checked against $\mathrm{LB}^\star$ and $\mathrm{UB}$. A value counts as below or above only if it differs by more than a relative $10^{-6}$, the solver tolerance set in \cite{bienstock2024}.}
\label{tab:bv}
\footnotesize
\setlength{\tabcolsep}{2pt}
\begin{tabular}{l r r r r}
\toprule
 & & \multicolumn{2}{c}{not optimal} & \\
\cmidrule(lr){3-4}
solver & reported & below $\mathrm{LB}^\star$ & above $\mathrm{UB}$ & consistent\\
\midrule
MOSEK & 21 & 21 ($4.5\e{-3}$) & 0 & 0\\
Gurobi & 8 & 6 ($4.7\e{-3}$) & 0 & 2\\
Knitro & 20 & 0 & 5 ($2.8\e{-3}$) & 15\\
\midrule
total & 49 & 27 & 5 & 17\\
\bottomrule
\end{tabular}
\end{table}

Published values show the same problem. We rebuilt the 27 large instances of Bienstock and Villagra \cite[Table~6]{bienstock2024} with their data pipeline and model and solved each one with Clarabel. As for \Cref{tab:audit}, its multipliers give the certified bound $\mathrm{LB}^\star$, and where its primal point is feasible to $3\times10^{-8}$, the cost of that point gives an approximate upper bound $\mathrm{UB}$. A reported value below $\mathrm{LB}^\star$ is thus provably unattainable, and one above $\mathrm{UB}$ is not optimal up to that tolerance. Of the 49 values they report, 27 lie below $\mathrm{LB}^\star$ (\Cref{tab:bv}). Five of Knitro's values lie above $\mathrm{UB}$, and its other fifteen match $\mathrm{LB}^\star$ to $10^{-6}$, which confirms that the model and data agree. On 10 of the 27 instances, no solver reported a correct value.

\begin{table}[t]
\centering
\caption{case78484 at default settings.}
\label{tab:78484}
\footnotesize
\setlength{\tabcolsep}{2.2pt}
\begin{tabular}{l l r r r}
\toprule
solver & status (s) & cost & dual obj. & $\cert$\\
\midrule
MOSEK & iteration limit (419) & 14\,407\,262$^\ast$ & 14\,407\,226 & 14\,869\,277\\
Gurobi & numerical error (36) & none & none & --\\
Clarabel & iteration limit (561) & none & 9\,913\,695 & 12\,722\,131\\
SCS & optimal (840) & 14\,827\,919$^\ast$ & 14\,827\,919 & 14\,828\,133\\
Ipopt$^\dagger$ & locally solved (1664) & 15\,180\,702$^\ast$ & 15\,231\,288$^\S$ & \textbf{15\,180\,761.19}\\
\bottomrule
\multicolumn{5}{>{\raggedright\arraybackslash}p{0.97\columnwidth}}{$^\ast$Below the bold bound, so infeasible. $^\S$Above the certificate, so not certified. $^\dagger$Nonlinear form, mapped as in Appendix~\ref{app:cone}, dual objective from JuMP.}
\end{tabular}
\end{table}

Beyond exposing wrong values, the certificate turns failed runs into useful bounds. On case30000\_goc, Clarabel ends with a numerical error and no primal point, yet its last multipliers give a higher bound than those of Gurobi, reported optimal, and of MOSEK. On case78484 (\Cref{tab:78484}), the certificate of MOSEK's unfinished multipliers already shows that SCS's ``optimal'' cost is too low. The highest certified value comes from Ipopt's multipliers. Every reported cost lies below it, so by \eqref{eq:infeas} every returned point is infeasible. With tighter settings, MOSEK and Clarabel still end $1.1\times10^{-3}$ and $4.3\times10^{-7}$ below it. At default settings the closest cost, Ipopt's own, lies below it by a relative $3.9\times10^{-6}$. This is small, but no feasibility tolerance reveals it, and no fixed safety margin fits every solver, since the worst errors in \Cref{tab:audit} range from $3.0\times10^{-5}$ to 4.9 (relative). The unfinished runs gain the most, since their multipliers certify bounds $3.2\%$ and $28\%$ above their own dual objectives.

Errors of this size exceed the default relative gap of $10^{-4}$ of branch-and-bound solvers such as Gurobi and CPLEX. There, a failed node solve treated as infeasible discards a subtree that may contain the optimum, and a violating incumbent prunes every node above its cost \cite{neumaier2004,hoen2025}. The certificate removes the first failure, since it bounds from any multipliers, and detects the second whenever an incumbent costs less than a certified bound.

\begin{figure}[t]
\centering
\includegraphics[width=0.92\columnwidth]{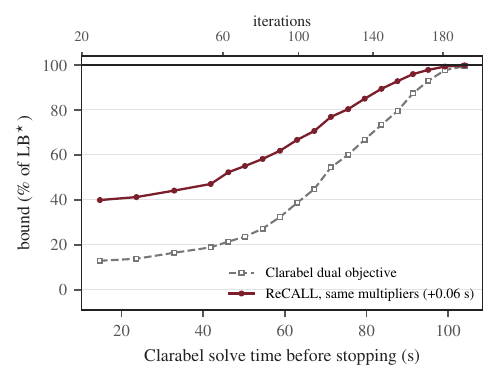}
\caption{Clarabel on case24464\_goc, stopped after a fixed number of iterations and otherwise at its default settings. Certifying each run's multipliers adds 0.06 s.}
\label{fig:rescue}
\end{figure}

The gain holds along an unfinished solve (\Cref{fig:rescue}). On case24464\_goc, Clarabel stops at its iteration limit without converging. After 20 iterations, its dual objective is 13\% of $\mathrm{LB}^\star$, while the certificate of the same multipliers is 40\%. The certificate stays ahead by \$0.7 to 0.8 million per hour for the first 100 iterations. At the iteration limit, the dual objective and the certificate are 0.57\% and 0.18\% below $\mathrm{LB}^\star$, respectively.

\subsection{A year of loads from one pool}
\label{sec:res-year}
The main use of a pool is to bound every hour of a year tightly without solving each hour. Three annual load series are used. On case2000\_goc and case10000\_goc, we take the PGLib load as the annual peak and scale it by the hourly 2016 system curves of the ACTIVSg cases \cite{activsg2021}, with independent $\pm3\%$ per-bus noise. The third series is built from real load data. PGLib's EPIGRIDS case10192 is a synthetic grid of the RFCW region, which covers Michigan, Ohio and Indiana. LoadSmith \cite{loadsmith2026} builds hourly active and reactive loads for each bus of this region from hourly state loads in MISO and PJM records, utility class profiles and land cover. The total load ranges from 0.45 to 1.0 of the peak, and each bus follows its own pattern. Each pool is built from solves at random loads that use no hour of the year (Appendix~\ref{app:year}) and is evaluated at every hour, and the gap of each hour is to its own certified bound. In \Cref{tab:year}, the ReCALL times are for building the pool, wall clock on 16 cores, and for bounding every hour from it on one core. For reference, the Clarabel column is the wall-clock time to solve every hour on 16 cores.

\begin{table}[t]
\centering
\caption{A year of hourly bounds.}
\label{tab:year}
\footnotesize
\setlength{\tabcolsep}{2.1pt}
\begin{tabular}{l r rrr rrr}
\toprule
case & $K$ & \multicolumn{3}{c}{gap} & \multicolumn{2}{c}{ReCALL} & Clarabel\\
\cmidrule(lr){3-5}\cmidrule(lr){6-7}\cmidrule(lr){8-8}
& & mean & max & $\le10^{-4}$ & pool & year & year\\
\midrule
2000\_goc & 81 & $1.1\e{-4}$ & $8.7\e{-4}$ & 69\% & \multirow{2}{*}{54 s} & 0.29 s & \multirow{2}{*}{56 min}\\
 & \textbf{81 mix} & $\mathbf{4.5\e{-5}}$ & $2.7\e{-4}$ & 82\% & & 0.88 s & \\
\midrule
10000\_goc & \textbf{33} & $\mathbf{1.4\e{-7}}$ & $1.0\e{-4}$ & $>$99.9\% & 34 s & 0.86 s & 64 min\\
\midrule
10192 & 133 & $4.8\e{-5}$ & $9.8\e{-4}$ & 90\% & \multirow{2}{*}{7.3 min} & 2.2 s & \multirow{2}{*}{5.5 h}\\
EPIGRIDS & \textbf{133 mix} & $\mathbf{2.9\e{-5}}$ & $7.8\e{-4}$ & 95\% & & 4.1 s & \\
\bottomrule
\end{tabular}
\end{table}

A pool bounds a whole year in seconds, and, construction and mixing included, it costs 38 to 110 times less than solving every hour (\Cref{tab:year}). \Cref{alg:greedy} stops after 81, 33 and 161 solves on case2000\_goc, case10000\_goc and EPIGRIDS, of which 133 succeed on EPIGRIDS. Without mixing, the mean gap is $1.4\times10^{-7}$ on case10000\_goc, and mixing brings it to $4.5\times10^{-5}$ on case2000\_goc and $2.9\times10^{-5}$ on EPIGRIDS, lowering it by about 60 and 40\%, though the worst EPIGRIDS hour changes little. The pool also bounds the 230 EPIGRIDS hours on which Clarabel fails even after a retry, and the 48 case2000\_goc hours on which it fails.

\subsection{Pool size, selection and mixing}
\label{sec:res-K}

\begin{figure}[t]
\centering
\includegraphics{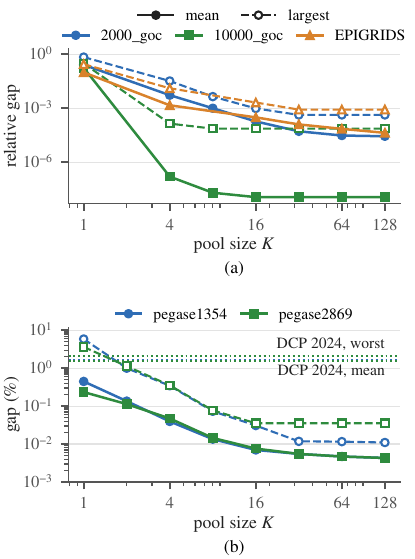}
\caption{Gap of ReCALL against pool size $K$. (a) The three annual series of \Cref{tab:year}. (b) The DCP 2024 protocol of part (a) of \Cref{tab:dcp}, with gaps to the reference of DCP, the dual objective of Clarabel in 128-bit arithmetic. Solid lines give the mean gap, geometric in (b), and dashed lines the largest. Dotted lines give the mean and worst gaps reported for DCP 2024. Each load's own certified bound lies within $7\times10^{-6}$ of this reference, and above it on 615 of the 1497 pegase1354 loads.}
\label{fig:gapK}
\end{figure}

\begin{figure*}[t]
\centering
\includegraphics[width=\textwidth]{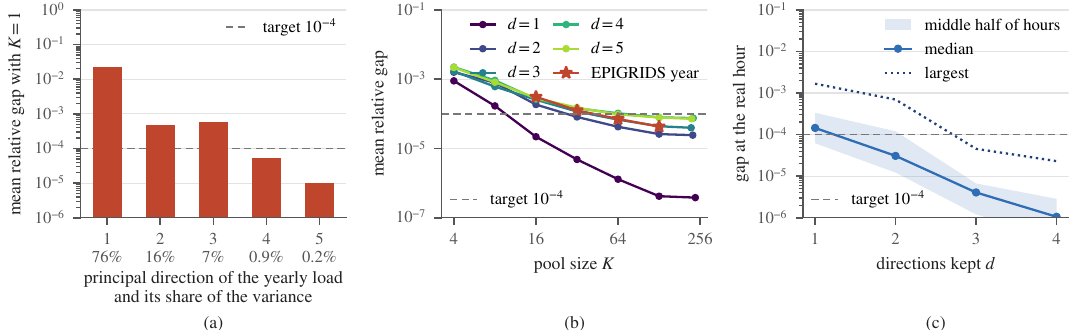}
\caption{Effective load dimension of the EPIGRIDS year. (a) Mean gap with $K=1$ along each principal direction of the yearly load, from one solve at the mean load, and the direction's share of the load variance. (b) Mean gap against $K$ when the load varies uniformly over the year's range along its top $d$ directions, with the EPIGRIDS year of \Cref{tab:year}. The curves end at the 219 to 235 solved samples of each $d$. (c) Gap at the real hour of the multipliers solved at its projection onto the top $d$ directions, over the tested hours.}
\label{fig:dims}
\end{figure*}

The year results raise the question of how many pieces a pool needs. The answer depends on the system (\Cref{fig:gapK}a). On case2000\_goc the gap falls quickly up to $K=64$ and then levels off near $3\times10^{-5}$, while on EPIGRIDS it is still falling at $K=128$. The case2000\_goc year is one system curve with small per-bus noise, so its load varies along one direction and a few pieces suffice.

On the EPIGRIDS year, every bus follows its own profile, but only three directions of load change bend the cost enough that one piece leaves a gap above $10^{-4}$ (\Cref{fig:dims}a). The more such directions the load varies along, the more pieces a pool needs (\Cref{fig:dims}b), while ignoring all other directions costs less than $10^{-4}$ at every tested hour (\Cref{fig:dims}c). The pool size is thus set by a few directions, not by the 7216 loads.

Selection matters most for small pools. With eight pieces on case2000\_goc, greedy selection lowers the worst hour from 0.19, the worst of ten random selections, to $4.3\times10^{-3}$.

\begin{table}[t]
\centering
\caption{Effect of mixing on held-out loads.}
\label{tab:mix}
\footnotesize
\setlength{\tabcolsep}{3pt}
\begin{tabular}{l r rr rrr}
\toprule
& & \multicolumn{2}{c}{gap drop (\%)} & \multicolumn{3}{c}{share of lift (\%)}\\
\cmidrule(lr){3-4}\cmidrule(lr){5-7}
case & $K$ & mean & max & cost & cone & box\\
\midrule
pegase1354 & 8 & 25 & 46 & 0 & 38 & 62\\
 & 64 & 17 & 22 & 0 & 89 & 11\\
\midrule
2000\_goc & 16 & 59 & 69 & 56 & 20 & 24\\
 & 64 & 57 & 68 & 59 & 24 & 17\\
\midrule
EPIGRIDS & 64 & 50 & 15 & 74 & 26 & 0\\
 & 128 & 46 & 15 & 76 & 24 & 0\\
\bottomrule
\end{tabular}
\end{table}

\Cref{tab:mix} shows how much mixing lowers the gap of each pool, on the same stored multipliers, and which terms of \Cref{thm:mix} produce the lift. It uses 1497 random loads on pegase1354 (Appendix~\ref{app:dcpproto}) and the hours of \Cref{tab:year}. Mixing improves every pool. The mean gap falls by 17 to 25\% on pegase1354 and by 46 to 59\% on the quadratic-cost grids, and the worst load improves on all three. On the EPIGRIDS year, mixing lowers the mean gap at every load level above half of the peak. The table of \Cref{alg:mix} costs one certificate per pair and step and is built once, in 16 s, 28 s and 12 min on 16 cores for the largest pool of each case. At a load, the scan then takes 0.08 to 0.4 ms on one core, about as long as evaluating the pool itself. At each load, the lift at the best pair and step is split into the changes from the cost, line, box and cone terms of \eqref{eq:cert}, and the parts are summed over loads. The line and box parts equal \eqref{eq:yline} and \eqref{eq:ybox}, and the cone part is at least \eqref{eq:ycone}. With linear costs (pegase1354), the cost part is zero and the lift comes from the cone and box terms, while with quadratic costs the cost part supplies 56 to 76\% of it. The line part stays below 1\% throughout.

\subsection{Comparison with learned dual proxies}
\label{sec:res-dcp}
Learned dual proxies are the closest alternative for bounding many loads quickly. DCP \cite{qiu2024} trains a neural network to output multipliers of the same relaxation and complete them to a valid bound. We compare on the two published test setups. The \emph{2024 protocol} of \cite{qiu2024} measures the gap to the SOC optimum on pegase1354 and pegase2869, and the \emph{2026 protocol} of \cite{qiu2026} measures the gap to the AC cost on pegase1354. ReCALL replaces the network by a pool built from 201 and 200 solves. We found no public release of their code. On the 2024 protocol, our instances are fresh draws from the same distributions. On the 2026 protocol, we use the public PGLearn data of pegase1354 \cite{pglearn}, with the pool built from its training split and tested on its test split. Appendix~\ref{app:dcpproto} lists every setting of both sides. ReCALL uses solved samples, while DCP trains without solver labels but does not report its training time.

On the 2024 protocol, ReCALL's gap is more than 300 times smaller than DCP's (\Cref{tab:dcp}a), and its bounds come 130 to 1300 times faster on one GPU and 5 to 6 times faster on one CPU core than DCP's on its GPU (\Cref{tab:dcp}b). A pool needs 201 offline solves of a few minutes on 16 cores instead of network training, and eight stored pieces already beat the proxy by two orders of magnitude (\Cref{fig:gapK}b). The 2026 protocol measures against AC costs and so includes the relaxation gap. Since the two papers' SOC floors differ, we compare the excess over each paper's own SOC floor, which is more than 100 times smaller for ReCALL than for the proxies, including the semidefinite one (\Cref{tab:dcp}c). The two floors differ mostly through the SOC model. The data of \cite{qiu2026} come from PGLearn \cite{pglearn}, whose SOC model gives parallel branches separate voltage products. On our test loads, the SOC objective PGLearn reports gives 1.414\%, close to the 1.444\% of \cite{qiu2026}, so the difference comes from the model and not from the loads. Label errors do not explain the difference, since labels from the PGLearn pipeline are accurate to about $10^{-6}$.

\begin{table}[t]
\centering
\caption{DCP (quoted from \cite{qiu2024,qiu2026}) and ReCALL on the same protocols.}
\label{tab:dcp}
\footnotesize
\setlength{\tabcolsep}{1.9pt}
\begin{tabular}{l ccc}
\toprule
\multicolumn{4}{l}{(a) 2024 protocol, gap to SOC optimum (\%), geo.\ mean / max$^a$}\\
& pegase1354 & pegase2869 & \\
\midrule
DCP & 1.62 / 2.08 & 1.57 / 2.11 & \\

ReCALL, $K=64$ & \textbf{0.0047} / \textbf{0.012} & \textbf{0.0047} / \textbf{0.035} & \\
\midrule
\multicolumn{4}{l}{(b) 2024 protocol, time for 512 instances (ms), $K=64$}\\
& pegase1354 & pegase2869 & \\
\midrule
DCP, RTX 6000 & 32 & 66 & \\
ReCALL, RTX PRO 6000 & 0.24 & 0.50 & \\
ReCALL, H200 & \textbf{0.04} & \textbf{0.05} & \\
ReCALL, one CPU core & 6.6 & 11.1 & \\
\midrule
\multicolumn{4}{l}{(c) 2026 protocol, pegase1354, gap to AC cost (\%), geo.\ mean}\\
& gap & excess over floor$^b$ & time\\
\midrule
SOC floor, this paper & 1.271 & -- & \\

ReCALL, $K=64$ & \textbf{1.292} & \textbf{0.021} & 0.24 ms$^c$\\
SOC floor, \cite{qiu2026} & 1.444 & -- & \\
DCP-SOC & 4.476 & 3.032 & 45 ms\\
DCP-SDP & 3.991 & 2.547 & 76.6 s\\
DCP-SDP, warm-started & 3.942 & 2.498 & 20.4 s\\
\bottomrule
\multicolumn{4}{>{\raggedright\arraybackslash}p{0.97\columnwidth}}{$^a$References and hardware in Appendix~\ref{app:dcpproto}. $^b$Difference of geometric means. $^c$RTX PRO 6000; 4.7 ms on one CPU core.}
\end{tabular}
\end{table}

\subsection{Screening}
\label{sec:res-screen}
A pool also settles scenarios without solving them. We screened batches of 1000 fresh scenarios on case2000\_goc, case10000\_goc and case30000\_goc with 64-piece pools built from 121, 151 and 81 solves. Pool samples and scenarios scale the PGLib load by a common factor in $[0.85,1.15]$ and by independent per-bus factors within $\pm5\%$. The question is which scenarios cost more than a threshold $T$, set at the median and the 90th and 99th percentiles of the costs of the solved scenarios in a random subsample of 100, 100 and 48. A scenario whose pool bound exceeds $T$ is settled without a solve, since $\lib\le v$ by \eqref{eq:support} and, under \Cref{ass:box}, $v$ is at most the ACOPF cost. On the subsample, the pool settles every scenario that truly exceeds a threshold and never settles one that does not. With construction included, screening a batch costs 6 to 11 times less than solving every scenario. The pool also bounds the 11 scenarios of the case10000\_goc subsample on which Clarabel stalls.

Infeasible scenarios are settled the same way. On pegase1354, scenarios scale the load by a common factor in $[0.7,1.1]$ and by independent per-bus factors in $[0.8,1.2]$. An infeasible solve at a sample scenario returns a multiplier $y$ with $\Phi_0(y;\cdot)>0$ there, and by \eqref{eq:infload} it proves every scenario of its half-space infeasible without a solve. A scenario far outside $\mathcal F$ can leave a wide unproved band, so we also solve once on its fence, defined after \eqref{eq:infload}, and add the new certificate (\Cref{fig:vslice}a). Repeating this from each new certificate gives successive fence rounds. \Cref{tab:infeas} compares the pools with solving each of 3000 test scenarios by Clarabel, which reports 253 infeasible after a median of 37 iterations. With 200 sample solves and two fence rounds, a pool proves 250 scenarios infeasible with 248 solves instead of 3000, and checks a scenario in $20\,\mu$s on one core against 2.9 s for a Clarabel solve. With 1600 samples and two rounds it proves 254. These include two scenarios that Clarabel reports almost optimal, also with tighter tolerances, at points that violate the constraints by $1.5\times10^{-3}$ and $2.7\times10^{-3}$. A scenario that no certificate proves is left to a solve.

\begin{table}[t]
\centering
\caption{Infeasible test scenarios of pegase1354, of 3000. Solves include fence solves, and times are per scenario on one core. Wrong status counts scenarios proved infeasible that the solver reports almost optimal.}
\label{tab:infeas}
\footnotesize
\setlength{\tabcolsep}{3pt}
\begin{tabular}{l r r r r}
\toprule
 & offline & online time & & wrong\\
& solves & per scenario & proved & status\\
\midrule
Clarabel, every scenario & 3000 & 2.9 s & 253 & 2\\
Pool, 200 samples & 200 & $8.7\,\mu$s & 234 & 0\\
\quad + one fence round & 224 & $13.5\,\mu$s & 248 & 0\\
\quad + two fence rounds & 248 & $19.7\,\mu$s & 250 & 0\\
Pool, 1600 samples & 1600 & $37\,\mu$s & 250 & 0\\
\quad + one fence round & 1760 & $68\,\mu$s & 253 & 0\\
\quad + two fence rounds & 1911 & $96\,\mu$s & 254 & 0\\
\bottomrule
\end{tabular}
\end{table}

\section{Conclusion}
\label{sec:conclusion}

The results show that solving every ACOPF instance is not necessary to obtain tight, reliable lower bounds across changing operating conditions. A relatively small number of solved instances can provide certified bounds for thousands of unseen loads, often more accurately and efficiently than learned dual proxies. The number of pieces a pool needs is set by the few load directions along which the cost curves, not by the size of the network. Even when loads vary independently across thousands of buses, only a few directions of variation may significantly affect the optimal cost. This makes reusing information from previous solves a practical alternative to repeatedly solving or training models for new operating points.

A relaxation value that a solver reports can be unattainable, even under an optimal status. Before such a value is used to prove optimality or to prune a search, it should be certified. Since the certificate also accepts multipliers from failed solves, it is most useful on large networks, where such failures are common.

The current approach assumes fixed network data and a common variable box, and its performance on unseen loads depends on how well the sampling procedure covers the relevant operating conditions. Future work includes building pools from interior-point solves on GPUs, whose multipliers the same pass certifies, and deriving tight cone multipliers for stronger relaxations, such as the QC and semidefinite ones.

\appendices
\renewcommand{\thesubsection}{\thesection.\arabic{subsection}}
\renewcommand{\thesubsectiondis}{\thesection.\arabic{subsection}}
\section{Proofs}
\label{app:proof}

\subsection{Proof of \texorpdfstring{\Cref{thm:mix}}{Theorem 2}}
\label{app:mixproof}
Fix $b$ and $\theta\in\Theta_K$, write $y:=y(\theta)$, and let $B_i(\rho):=\lo x_i\rho^+-\up x_i\rho^-$ be the box term of entry $i$.

\emph{Remainder.} By \eqref{eq:support}, $\cert(y_k;b)=v(b)-\varepsilon_k-\Delta_k(b)$ for every $k$. Averaging with the weights $\theta_k$ and using \eqref{eq:pair},
\begin{equation*}
v(b)-\cert(y;b)=\textstyle\sum_k\theta_k\big(\varepsilon_k+\Delta_k(b)\big)-J(\theta),
\end{equation*}
so \eqref{eq:mixgap} follows once $J(\theta)\ge\Upsilon(\theta)$ is shown.

\emph{Split of $J$.} In \eqref{eq:cert}, $u_0$ pairs the tight values of the cost cones with $\tfrac12$ and those of the line cones with $r_e$, and the Jabr cones have no constant, so
\begin{align*}
\kappa(y)=&\gamma+\mu^\T d-\tfrac12\textstyle\sum_{g}d^\star_{t_1,g}(y)-\sum_{e}r_e\,d^\star_{e,1}(y)\\
&+\textstyle\sum_{i}B_i\big(\rho_i(y)\big).
\end{align*}
By \eqref{eq:Jkappa}, $J(\theta)$ is the sum, over these parts, of the value at $y$ minus the $\theta$-weighted average of the values at the $y_k$. The part $\gamma+\mu^\T d$ is affine in $y$ and the weights sum to one, so it contributes zero.

\emph{Cost and line parts.} Their contributions are, term by term, $\Upsilon_{\mathrm{cost}}$ and $\Upsilon_{\mathrm{line}}$ of \eqref{eq:ycost} and \eqref{eq:yline}. Each term is nonnegative because the tight values \eqref{eq:tight} are convex in $y$.

\emph{Gradient at the mixture.} Every entry of $\rho$ is affine in $y$ except the entry $\rho_{w_i}$ that multiplies $w_i$, which contains $-\tfrac12d^\star_{v_1,\ell}$ for each $\ell=(i,j)\in\Lb$. With $e_{w_i}$ the unit vector of that entry,
\begin{align*}
\rho(y)&=\textstyle\sum_k\theta_k\rho(y_k)+\tfrac12\sum_{\ell=(i,j)\in\Lb}\omega_\ell\,e_{w_i},\\
\omega_\ell&:=\textstyle\sum_k\theta_kd^\star_{v_1,\ell,k}-d^\star_{v_1,\ell}(\theta)\ \ge\ 0.
\end{align*}

\emph{Cone part.} The slopes of $B_{w_i}$ are $\lo w_i$ and $\up w_i\ge\lo w_i\ge0$, so $B_{w_i}$ is nondecreasing and rises by at least $\lo w_i$ per unit. Hence
\begin{align*}
B_{w_i}\big(\rho_{w_i}(y)\big)\ \ge\ &B_{w_i}\big(\textstyle\sum_k\theta_k\rho_{w_i}(y_k)\big)\\
&+\tfrac12\lo w_i\textstyle\sum_{\ell=(i,j)\in\Lb}\omega_\ell,
\end{align*}
and the last terms sum over the buses to $\Upsilon_{\mathrm{cone}}$ of \eqref{eq:ycone}. For every other entry, $\rho_i(y)=\sum_k\theta_k\rho_{ik}$.

\emph{Box part.} It remains to compare $B_i(\sum_k\theta_k\rho_{ik})$ with $\sum_k\theta_kB_i(\rho_{ik})$. With $P_i:=\sum_k\theta_k\rho_{ik}^+$ and $N_i:=\sum_k\theta_k\rho_{ik}^-$,
\begin{equation*}
\textstyle\sum_k\theta_k\rho_{ik}=P_i-N_i,\qquad \sum_k\theta_kB_i(\rho_{ik})=\lo x_iP_i-\up x_iN_i.
\end{equation*}
If $P_i\ge N_i$, then $B_i(P_i-N_i)=\lo x_i(P_i-N_i)$, and otherwise $B_i(P_i-N_i)=\up x_i(P_i-N_i)$. In both cases
\begin{equation*}
B_i(P_i-N_i)-\big(\lo x_iP_i-\up x_iN_i\big)=(\up x_i-\lo x_i)\min\{P_i,N_i\}\ \ge\ 0,
\end{equation*}
which sums over $i$ to $\Upsilon_{\mathrm{box}}$ of \eqref{eq:ybox}.

\emph{Total.} Adding the four parts gives $J(\theta)\ge\Upsilon_{\mathrm{cost}}+\Upsilon_{\mathrm{line}}+\Upsilon_{\mathrm{cone}}+\Upsilon_{\mathrm{box}}=\Upsilon(\theta)\ge0$.\hfill$\blacksquare$

\section{Mapping solver multipliers}
\label{app:cone}
JuMP returns the multipliers of every solver in one sign convention. The maps below put them in the convention of \eqref{eq:P}.

\subsection{Conic solvers}
A solver may pass a Jabr cone as $(aw_i,\,w_j/(2a),\,c_\ell,\,s_\ell)\in\Krsoc$ for any $a>0$, or as a Lorentz cone through the orthogonal map $(\chi_1,\chi_2,z)\mapsto\big((\chi_1+\chi_2)/\sqrt2,\,(\chi_1-\chi_2)/\sqrt2,\,z\big)$. A dual $(d_1',d_2',d')$ for the scaling $a$ enters the Lagrangian as $d_1'aw_i+d_2'w_j/(2a)+d'^\T(c_\ell,s_\ell)$, so $(d_{v_1,\ell},d_{v_2,\ell},d_{v,\ell})=\big(2ad_1',\,d_2'/(2a),\,d'\big)$ in the convention of \eqref{eq:P-jabr}, and $2d_{v_1,\ell}d_{v_2,\ell}=2d_1'd_2'$ does not depend on $a$. A Lorentz dual $\varpi=(\varpi_0,\dots,\varpi_3)$ with $\varpi_0\ge\norm{(\varpi_1,\varpi_2,\varpi_3)}$ maps back to $(d_1',d_2',d')=\big((\varpi_0+\varpi_1)/\sqrt2,\,(\varpi_0-\varpi_1)/\sqrt2,\,(\varpi_2,\varpi_3)\big)$. PowerModels writes the cost cone as $(\tfrac12,t_g',p_g)\in\Krsoc$ with $t_g':=t_g/\alpha_g$. Equating its term in $\mathcal L$ with ours,
\begin{equation*}
d_1'\tfrac12+d_2't_g'+d'p_g=d_{t_1,g}\tfrac12+d_{t_2,g}t_g+d_{t,g}\sqrt{\alpha_g}\,p_g,
\end{equation*}
gives
\begin{equation*}
(d_{t_1,g},d_{t_2,g},d_{t,g})=\big(d_1',\ d_2'/\alpha_g,\ d'/\sqrt{\alpha_g}\big).
\end{equation*}
The thermal cone $(r_e,P_e,Q_e)\in\Ksoc$ is the same in both, so its multipliers are used as returned.

\subsection{Nonlinear solvers}
Solvers for nonlinear programs receive each cone as one quadratic inequality, such as $w_iw_j-c_\ell^2-s_\ell^2\ge0$ with multiplier $\hat\eta_\ell\ge0$. We choose the cone multiplier whose term in $\mathcal L$ has the same gradient as the solver's term at the returned point $\hat x$,
\begin{equation*}
\nabla_x\,\dt_\ell^\T\big(\tfrac12w_i,\,w_j,\,c_\ell,\,s_\ell\big)=\hat\eta_\ell\,\nabla_x\big(w_iw_j-c_\ell^2-s_\ell^2\big)\big|_{\hat x},
\end{equation*}
so that $\rho$ equals the solver's own stationarity residual. This gives
\begin{equation*}
(d_{v_1,\ell},\,d_{v_2,\ell},\,d_{v,\ell})=\hat\eta_\ell\big(2\hat w_j,\ \hat w_i,\ -2(\hat c_\ell,\hat s_\ell)\big).
\end{equation*}
Since $2d_{v_1,\ell}d_{v_2,\ell}\ge\norm{d_{v,\ell}}^2$ exactly when $\hat w_i\hat w_j\ge\hat c_\ell^2+\hat s_\ell^2$, the multiplier lies in its cone when the returned point does, and \eqref{eq:repair} handles small violations. The other cones are converted the same way, and the linear rows keep their multipliers.

\ifarxiv
\emph{Safe rounding.} Each tight value is multiplied by $1+10^{-14}$, the cone inequality is checked with safe rounding, and the value is raised by the few units in the last place needed if the check fails. A kept scalar at most $10^{-12}$ times the largest entry of its block counts as zero, which sets the block to zero as in \eqref{eq:repair}. So does a tight value that overflows. The zero block lies in every cone.
\fi

\section{Annual load series and pools}
\label{app:year}
EPIGRIDS case10192 is the network for which LoadSmith was built, with angle-difference limits added. Of the 7216 PGLib loads, 5013 match a LoadSmith bus by number, 1949 sit on lower-voltage buses that LoadSmith does not list and take the profile of the LoadSmith bus wired to them, and 254 take the system-average profile. Each load is its PGLib value times its normalized LoadSmith profile, with one common factor chosen so that the annual peak of the total active load equals the PGLib total. The median correlation between a bus and the system total is 0.88.

On case2000\_goc and case10000\_goc, sample loads scale the PGLib load by a common factor, uniform from 0.02 below the lowest hour to 1.02, and by independent per-bus factors within $\pm5\%$. On EPIGRIDS, sample loads scale each bus by a common factor, a factor for its state, a share-weighted factor for its customer classes and $\pm5\%$ noise. In \Cref{tab:year}, \Cref{alg:greedy} draws 80, 32 and 160 samples on case2000\_goc, case10000\_goc and EPIGRIDS, and Clarabel solves 132 of the 160 EPIGRIDS samples. A pool's time covers its sample solves and the choice of pieces, and the neighbor pairs and the table of \Cref{alg:mix} for the mix rows take 7 s and 74 s more on 16 cores.

Gaps are taken over the hours Clarabel solves. These are all hours on case10000\_goc, 8736 of 8784 on case2000\_goc and 8530 of 8760 on EPIGRIDS, and the EPIGRIDS solve time includes the retries of failed hours. Year times are measured as in \Cref{sec:res-setup}.

\section{Protocol of the comparison with learned dual proxies}
\label{app:dcpproto}
The DCP numbers in \Cref{tab:dcp} are quoted from \cite{qiu2024,qiu2026}. The 2026 paper samples with PGLearn \cite{pglearn} but does not state which instances it used. Both sides of the comparison are set up as follows.

\emph{Model and data.} PGLib pegase1354 and pegase2869 (unchanged since v21.07; linear costs) in the SOC relaxation of \eqref{eq:P}; DCP uses the same cases and relaxation.

\emph{Loads, 2024 protocol.} Each instance scales every bus by a global factor uniform on $[0.8,u]$ times an independent lognormal factor $\exp(-0.05^2/2+0.05\,\epsilon)$, $\epsilon\sim N(0,1)$, the same on $P$ and $Q$, as in \cite{qiu2024}. With $u=1.05$ and $1.15$ our total loads span $[583.4,770.2]$ and $[1053.2,1527.4]$ p.u., against $[581.3,772.3]$ and $[1053.9,1529.8]$ reported by DCP. \emph{2026 protocol.} The public PGLearn data of pegase1354 \cite{pglearn}, whose sampler draws a global factor uniform on $[0.70,1.10]$ and independent per-load factors uniform on $[0.8,1.2]$ on $P$ and $Q$.

\emph{Instances.} In 2024, test loads are drawn i.i.d.\ (1500 per case) and used in draw order; none is sorted or selected. We drop only the 3 infeasible loads on pegase1354 (none on pegase2869). In 2026, the test loads are the 1125 loads of the first shard of PGLearn's test split, all of which PGLearn reports solved. DCP keeps the instances that both MOSEK and quad-precision Clarabel solve, which on pegase1354 drops 72 MOSEK failures and 221 infeasible instances \cite{qiu2024}.

\emph{Offline information.} ReCALL: in 2024, solves at 200 independent sample loads from the same distribution plus the nominal load (109 s and 282 s on 16 cores), and in 2026, solves at the first 200 loads of PGLearn's training split (57 s), no training. The pool of size $K$ is the first $K$ pieces of the greedy order computed on these samples; the test loads are used only for evaluation. DCP: a network trained self-supervised on 27000 sampled loads, without solver labels; its training time is not reported \cite{qiu2024}.

\emph{Reference and gap.} Gap $(R-L)/|R|$, summarized by the geometric mean and the maximum over instances, as reported by DCP. DCP: $R$ is the dual objective of Clarabel in 128-bit arithmetic with tolerance $10^{-12}$ (2024) or the Ipopt AC cost (2026). ReCALL: $R$ is the larger of the instance's certified bound and the cost of the point returned by a Clarabel solve at the test load (tolerances $10^{-8}$). The two differ by at most $1.4\times10^{-6}$ relative on pegase1354 and $6.8\times10^{-6}$ on pegase2869, and \Cref{tab:dcp}a is the same with either. For 2026, our AC reference is Ipopt 3.14 on PowerModels' polar AC model, kept when locally optimal, and the comparison is the excess over each paper's own SOC floor.

\emph{Hardware and timing.} Time to bound 512 instances once the pool or network exists. DCP: NVIDIA RTX 6000 GPU with an Intel Xeon 2.7 GHz host \cite{qiu2024,qiu2026}. ReCALL: the 512 bounds $\lib(b_j)$ from the 512 load vectors and the 64 stored pieces, in double precision. On the CPU, one core of an AMD EPYC 7763 in a single process with BLAS on one thread. On the GPU, one NVIDIA RTX PRO 6000 (Blackwell, Intel Xeon 6740E host) or H200 (Intel Xeon Platinum 8593Q host), with cuBLAS and the pool and loads in GPU memory, as for a network's inference. Each time is the median of 200 repetitions after five warm-up runs. With host transfers, the GPU times are 1.3 and 2.6 ms on the RTX PRO 6000 and 0.8 and 1.4 ms on the H200. The code checks that the timed values lie within $1.1\times10^{-11}$ (relative) of the rigorously rounded values behind \Cref{tab:dcp}a.

\section*{Acknowledgment}
Anthropic's Claude was used to help with text, code, and figures. Accountability for all content rests with the authors.

\bibliographystyle{IEEEtran}
\bibliography{bib}

\end{document}